%% file: main_arxiv.tex
\documentclass[twocolumn,prb,notitlepage,floats,superscriptaddress,amsmath,amssymb]{revtex4-2}

\usepackage[version=3]{mhchem} 
\usepackage{bm}
\usepackage[utf8]{inputenc}
\usepackage[T1]{fontenc}
\usepackage{graphicx}
\usepackage{upgreek}
\usepackage{color}
\usepackage{ulem}
\usepackage[breaklinks=true]{hyperref}
\usepackage{float}
\hypersetup{colorlinks, citecolor=blue, filecolor=blue ,linkcolor=blue , urlcolor=blue, pdftex}
\usepackage{sidecap}
\usepackage{amssymb}
\usepackage{amsmath}
\usepackage[caption=false]{subfig}
\usepackage{multirow}
\usepackage{booktabs}
\usepackage{xcolor}

\def \FUW{Faculty of Physics, University of Warsaw, 02-093 Warsaw, Poland}
\def \LNCMI T{ Laboratoire National des Champs Magnétiques Intenses, EMFL, CNRS UPR 3228, Université Grenoble Alpes, Université Toulouse, Université Toulouse 3, INSA-T, Grenoble and Toulouse 38042, France}
\def \SAO{Department of Physics, Federal University of São Carlos, 13565-905 São Carlos, Brazil}
\def \Wroclaw{Institute of Theoretical Physics, Wrocław University of Science and Technology, 50-370 Wrocław, Poland}
\def \LNCMI{LNCMI, UPR 3228, CNRS, EMFL, Universit\'e Grenoble Alpes, 38000 Grenoble, France}
\def \Czech {Department of Inorganic Chemistry, University of Chemistry and Technology Prague, 166 28 Prague 6, Czech Republic}

\begin{document}

\title{Mode-Selective Raman Polarization Switching in the Layered Mott Insulator VOCl }

\author{Chinmay K. Mohanty}
\email{c.mohanty@uw.edu.pl}
\affiliation{\FUW}
\affiliation{\LNCMI}
\author{Igor Antoniazzi}
\affiliation{\SAO}
\author{Tomasz Wo\'zniak}
\affiliation{\FUW}\affiliation{\Wroclaw}
\author{Katarzyna Olkowska-Pucko}
\affiliation{\LNCMI T}
\author{Jakub Iwa\'nski}
\affiliation{\FUW}
\author{Iva Plutnarov\'a}
\affiliation{\Czech}
\author{Amit~S.~Pawbake}
\affiliation{\LNCMI}
\author{Zdeněk Sofer}
\affiliation{\Czech}
\author{Andrzej Wysmołek}
\affiliation{\FUW}
\author{Adam Babi\'nski}
\affiliation{\FUW}
\author{Cl\'ement Faugeras}
\affiliation{\LNCMI}
\author{Maciej R. Molas}
\email{maciej.molas@fuw.edu.pl}
\affiliation{\FUW}

\begin{abstract}

Optical resonances offer a route to tailoring polarization-dependent light–matter interactions in anisotropic layered materials. 
Here, we demonstrate mode-selective Raman polarization switching in the layered Mott insulator VOCl. 
Tuning the excitation energy switches the dominant polarization direction of the $\mathrm{A_g^1}$ phonon by nearly $90^\circ$ between 1.96 and 2.21 eV and that of the $\mathrm{A_g^3}$ phonon between 2.21 and 2.41 eV, whereas the $\mathrm{A_g^2}$ mode retains its preferred orientation. 
Optical absorption measurements and complex Raman-tensor analysis indicate that these distinct switching intervals are consistent with mode-dependent coupling to anisotropic electronic resonances. 
Remarkably, the switching persists in both the antiferromagnetic and paramagnetic phases, demonstrating that magnetic ordering is not essential for this effect.
Furthermore, the switching is also observed in exfoliated VOCl flakes. 
These findings reveal an excitation-energy-selective route to tailoring phonon-specific polarized Raman responses in layered magnetic materials.

\end{abstract}

\maketitle

%XXXXXXXXXXXXXXXXXXXXXXXX        INTRO
%\section*{Introduction \label{sec:Intro}}
In anisotropic van der Waals (vdW) materials, the polarization dependence of Raman scattering (RS) is governed not only by crystal symmetry but also by the electronic states mediating light–matter interactions~\cite{loudon1964raman}. 
Near electronic resonances, changes in the amplitudes and relative phases of Raman tensor elements can substantially modify the polarization response of individual phonon modes~\cite{Pimenta2021,Resende2021,Han2022BP}. 
This sensitivity to excitation energy provides an opportunity to investigate mode-specific electron–phonon interactions and tailor polarization-dependent Raman responses in layered materials~\cite{zhang2015phonon}.

Excitation-energy-dependent Raman polarization anisotropy has been reported in several low-symmetry materials~\cite{Ling2016,Mao2019,Zawadzka2021,Antoniazzi2023}. 
In black phosphorus, the polarized Raman response is strongly influenced by excitation wavelength and optical anisotropy, including birefringence and dichroism~\cite{Kim2015BP,Mao2016BP}. 
Particularly relevant is the layered antiferromagnet CrSBr, where the dominant Raman polarization direction of one phonon mode rotates by approximately $90^\circ$ upon changing the excitation energy, while other modes retain their preferred orientations~\cite{Mondal2025,aftab2026layer}. 
Related excitation-energy-dependent resonant Raman phenomena have also been reported in CrSBr~\cite{Sahu2025CrSBr}. 
These findings raise a broader question: can different phonon modes within the same material exhibit polarization switching in distinct excitation-energy intervals, reflecting their selective interactions with anisotropic electronic states?

The layered Mott insulator VOCl offers a suitable platform for addressing this question. 
It exhibits an indirect electronic gap of approximately 2~eV associated with its correlated electronic structure~\cite{glawion2009electronic,duan2026colossal,amirabbasi2023lattice}, together with pronounced in-plane optical anisotropy~\cite{wang2022plane}.
Moreover, VOCl undergoes an antiferromagnetic transition at $T_{\mathrm{N}}\approx80$~K, accompanied by a small orthorhombic-to-monoclinic structural distortion~\cite{schonleber2009phase,villalpando2022chemical}. 
Its magnetic and magnetoelastic properties have been investigated using diffraction and Raman spectroscopy~\cite{wiedenmann1983magnetic,komarek2009strong,wang2021spin}. 
These properties enable us to investigate how electronic resonances influence the polarization response of individual phonons and whether the resulting behavior depends on magnetic ordering.

Here, we demonstrate mode-selective Raman polarization switching in VOCl by tuning the excitation photon energy. 
Polarization-resolved RS measurements reveal that the dominant polarization direction of the $\mathrm{A}_{\mathrm{g}}^1$ mode switches by nearly $90^\circ$ between excitation energies of 1.96~eV and 2.21~eV, whereas the $\mathrm{A}_{\mathrm{g}}^3$ mode exhibits a comparable switching between 2.21~eV and 2.41~eV.
In contrast, the $\mathrm{A}_{\mathrm{g}}^2$ mode retains a constant polarization direction, independent of the excitation energy. 
Combined optical absorption measurements and complex Raman-tensor analysis suggest that this behavior is associated with mode-dependent resonant electron–phonon interactions. 
Notably, the switching persists across the antiferromagnetic and paramagnetic phases and is also observed in an exfoliated VOCl flake. 
These findings reveal excitation-energy-dependent selectivity in the polarized Raman response of a layered Mott insulator.

\begin{figure*}[t]
\subfloat{}%
       \includegraphics[width=1\linewidth]{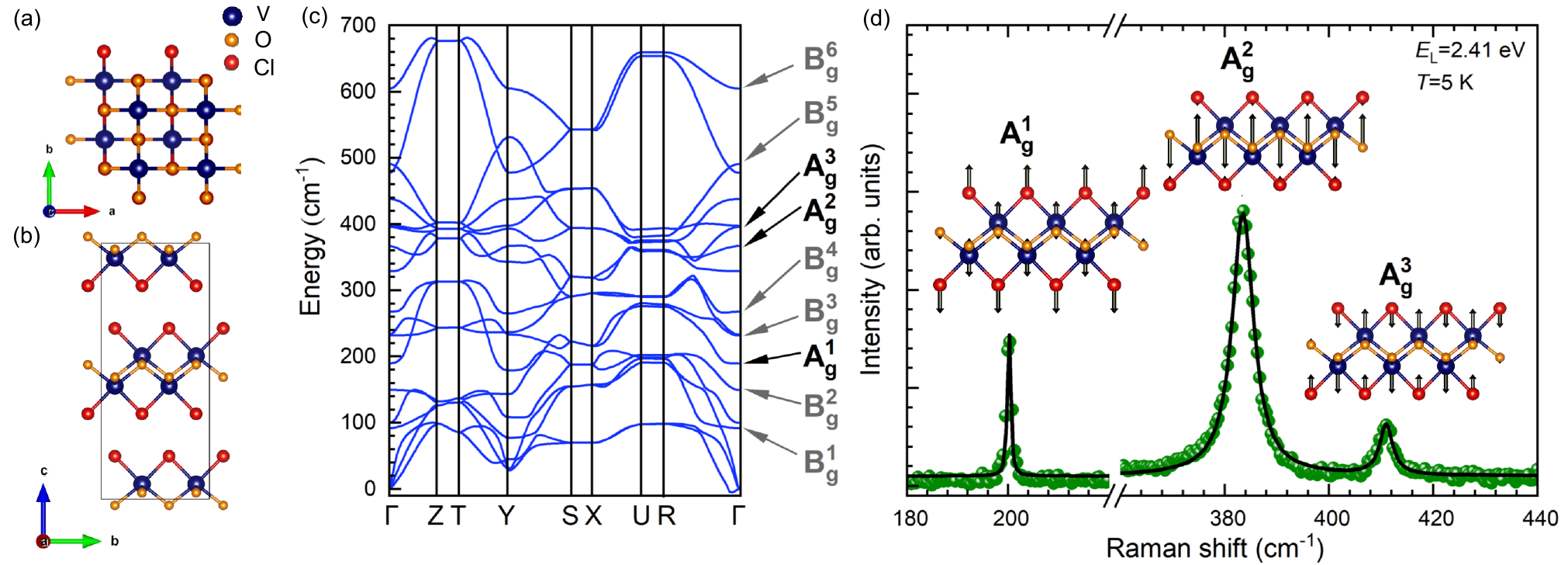}
      \caption{Crystal structure and vibrational properties of VOCl. 
    (a,b) Top (along the $c$ axis) and side (along the $a$ axis) views of the low-temperature monoclinic crystal structure, respectively. 
    (c) DFT-calculated phonon dispersion of bulk monoclinic VOCl. 
    The Raman-active modes at the $\Gamma$ point are labeled according to their symmetries, with $\mathrm{A}_{\mathrm{g}}$ and $\mathrm{B}_{\mathrm{g}}$ modes shown in black and dark gray, respectively. 
    (d) Raman spectrum of a bulk VOCl single crystal measured at $T=5$ K using an excitation energy of $E_{\mathrm{L}}=2.41$ eV and a laser power of 500 $\mu$W. 
    The black dashed line represents a fit to the experimental spectrum. 
    Schematics illustrate the DFT-calculated atomic displacement patterns of the three observed $\mathrm{A}_{\mathrm{g}}$ modes.
}
     \label{fig:fig1}
\end{figure*}

%%%%%%%%%%%%%%%%% Results
%\section*{Results and Discussion \label{results}}
%%%%%%%%%%%%%%%% Crystal structure
%\subsection*{Crystal structure and Raman-active phonons}\label{sec:crystal}

To establish the structural and vibrational basis for the excitation-energy-dependent Raman response, we first examined the crystal structure and lattice dynamics of VOCl. 
At low temperatures, VOCl adopts a slightly distorted monoclinic structure (space group $\mathrm{P2/n}$, No.~13), consisting of vdW-coupled layers of distorted VO$_4$Cl$_2$ octahedra [Figs.~\ref{fig:fig1}(a,b)]~\cite{schonleber2009phase,wang2021atomic}. 
First-principles phonon calculations [Fig.~\ref{fig:fig1}(c)] predict three $\mathrm{A}_{\mathrm{g}}$ and six $\mathrm{B}_{\mathrm{g}}$ Raman-active modes at the $\Gamma$ point. 
Additional details of the crystal structure, lattice parameters, phonon symmetry analysis, and calculated phonon density of states are provided in Section S1 of the Supporting Information (SI).

The Raman spectrum of bulk VOCl measured at $T=5$~K using an excitation energy of 2.41~eV [Fig.~\ref{fig:fig1}(d)] reveals three prominent modes at approximately 200.2~cm$^{-1}$, 383.1~cm$^{-1}$, and 409.6~cm$^{-1}$, assigned to $\mathrm{A}_{\mathrm{g}}^1$, $\mathrm{A}_{\mathrm{g}}^2$, and $\mathrm{A}_{\mathrm{g}}^3$, respectively. 
Their calculated frequencies of 189.5~cm$^{-1}$, 367.0~cm$^{-1}$, and 395.5~cm$^{-1}$ reproduce the experimental ordering and support these assignments. 
Although all three modes involve predominantly out-of-plane atomic displacements, their vibrational patterns differ considerably [Fig.~\ref{fig:fig1}(d)]. The $\mathrm{A}_{\mathrm{g}}^1$ mode is dominated by Cl vibrations, $\mathrm{A}_{\mathrm{g}}^2$ involves primarily relative displacements of O and Cl atoms, and $\mathrm{A}_{\mathrm{g}}^3$ exhibits pronounced opposite displacements of the V and Cl sublattices.
A comparison of the experimentally measured and calculated Raman mode frequencies is provided in Section S2 of the SI.
The $\mathrm{B}_{\mathrm{g}}$ modes become Raman-active upon tilting the sample with respect to the light propagation direction, as shown in Section~S3 of the Supplementary Information.
A comparison of the experimentally measured and calculated Raman mode frequencies is provided in Section S3 of the SI.
These distinct vibrational patterns have been used to explain phenomenologically the layer dependence of the Raman scattering response of other orthorhombic vdW magnets such as CrSBr~\cite{Torres2023} or CrOCl~\cite{Riccardi2026CrOCl} motivate an investigation of how electronic resonances affect the Raman intensities and polarization responses of individual phonon modes.

\begin{figure*}[t]
\subfloat{}%
\includegraphics[width=1\linewidth]{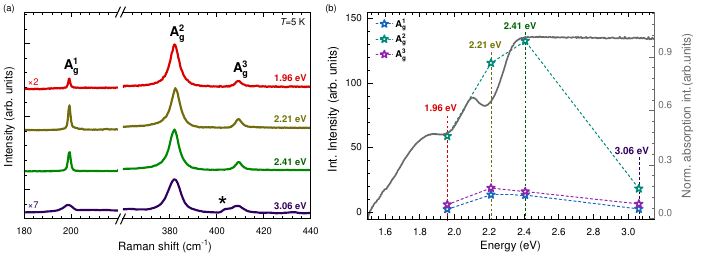}
    \caption{ 
    Excitation-energy-dependent Raman scattering in bulk VOCl.
    (a) Raman spectra measured at $T=5$ K using excitation energies of 1.96, 2.21, 2.41, and 3.06 eV and a laser power of 500 $\mu$W. 
    The spectra are vertically offset for clarity, with scaling factors indicated where applied. 
    The asterisk marks an additional feature near the $\mathrm{A}_{\mathrm{g}}^3$ mode under 3.06 eV excitation. 
    (b) Integrated intensities of the $\mathrm{A}_{\mathrm{g}}^1$, $\mathrm{A}_{\mathrm{g}}^2$, and $\mathrm{A}_{\mathrm{g}}^3$ modes (symbols, left axis), together with the normalized optical absorption spectrum (dark gray curve, inner right axis) measured at $T=5$ K. 
    Vertical dashed lines indicate the excitation energies used for Raman measurements.
    }
    \label{fig:fig2}
\end{figure*}

%%%%%%%%%%%%%%%%%%%%% Resonant conditions
%\subsection*{Resonant Raman response of VOCl}
%\label{sec:raman}

We next investigated the excitation-energy dependence of Raman scattering in bulk VOCl at $T=5$~K using four excitation energies: 1.96~eV, 2.21~eV, 2.41~eV, and 3.06~eV [Fig.~\ref{fig:fig2}(a)]. 
All three $\mathrm{A}_{\mathrm{g}}$ modes are observed at each excitation energy, but their intensities vary substantially. 
As shown in Fig.~\ref{fig:fig2}(b), the integrated Raman intensities exhibit a pronounced nonmonotonic dependence on excitation energy, with a strong enhancement in the 2.21-2.41~eV range followed by a substantial decrease at 3.06~eV. 
Notably, the strongest responses of the $\mathrm{A}_{\mathrm{g}}^1$ and $\mathrm{A}_{\mathrm{g}}^3$ modes occur at 2.21~eV, whereas the $\mathrm{A}_{\mathrm{g}}^2$ mode reaches its maximum intensity at 2.41~eV, indicating a mode-dependent excitation-energy response.

To explore the origin of this enhancement, we compared the Raman intensities with the optical absorption spectrum [Fig.~\ref{fig:fig2}(b)]. 
The absorption spectrum exhibits features near 1.85~eV and 2.1~eV, followed by a pronounced increase around 2.4~eV. 
Previous optical studies and theoretical calculations have identified electronic excitations involving V $3d$ states and ligand $p$ orbitals in this energy range~\cite{bogdanov2011abinitio,duan2026colossal}. 
The enhanced Raman response in the vicinity of these absorption features is consistent with resonant scattering involving intermediate electronic states, whose contributions may depend on the phonon mode. 
Mode-dependent resonance enhancement has also been observed in other layered materials, including transition metal dichalcogenides and vdW magnets~\cite{carvalho2015symmetry,molas2017raman,kipczak2024resonant,antoniazzi2023effect}.

The measured Raman intensity, however, depends not only on the intrinsic scattering efficiency but also on optical propagation effects, including wavelength-dependent reflection, absorption, birefringence, and penetration depth~\cite{cardona1982light,velson2020rigorous,Kim2015BP,Mao2016BP}. 
In particular, the pronounced suppression of the Raman intensity at 3.06~eV, despite strong optical absorption, may reflect both a reduced optical penetration depth and changes in the intrinsic resonant scattering efficiency. Since the wavelength- and polarization-dependent complex refractive index of VOCl is not established here, these contributions cannot be quantitatively separated.

A similar nonmonotonic Raman response is observed in bulk VOCl at $T=300$~K (Section S4 of the SI) and in an approximately 80-nm-thick exfoliated flake (Sections S5 and S6 of the SI). 
These observations indicate that the excitation-energy-dependent enhancement is preserved across different magnetic phases and sample forms, and is a strong evidence that the effect is related to the properties of the different electronic bands addressed by varying the excitation energy. 
The distinct excitation energies corresponding to the strongest responses of individual phonon modes further motivate an investigation of their polarization dependence.

\begin{figure*}[t]
\subfloat{}%
\centering
\includegraphics[width=1\linewidth]{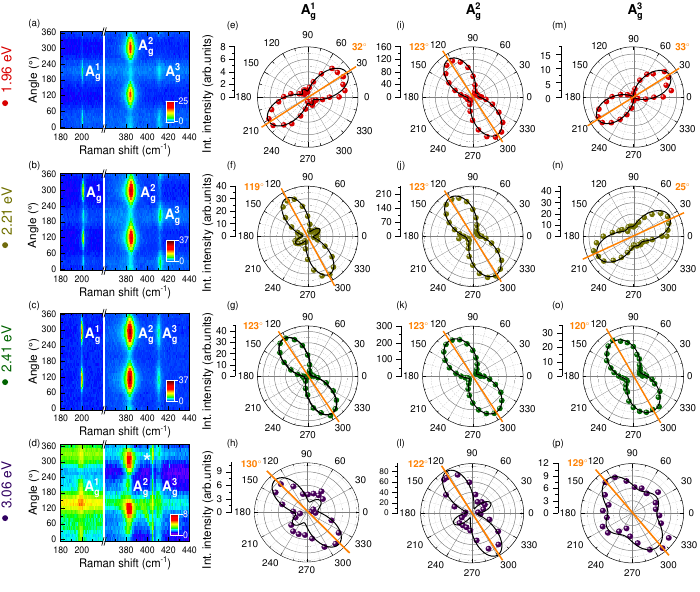}
\caption{
    Excitation-energy-dependent Raman polarization response of bulk VOCl at $T=5$ K in the co-linear (XX) configuration. 
    (a–d) False-color maps of Raman spectra recorded as a function of the laboratory polarization angle $\theta_{\mathrm{lab}}$ at excitation energies of 1.96, 2.21, 2.41, and 3.06 eV, respectively. 
    (e–h), (i–l), and (m–p) Corresponding polar plots of the integrated Raman intensities of the $\mathrm{A}_{\mathrm{g}}^1$, $\mathrm{A}_{\mathrm{g}}^2$, and $\mathrm{A}_{\mathrm{g}}^3$ modes, respectively. 
    Black curves represent fits to the polarization-dependent Raman intensities. 
    The indicated angles denote the orientations of the intensity maxima relative to the laboratory reference axis.
 }
\label{fig:fig3}
\end{figure*}

%%%%%%%%%%%%%%%%%%%% Polarization
%\subsection*{Polarization-resolved Raman scattering in VOCl} 
%\label{sec:polarization}

To investigate how the excitation energy modifies the Raman polarization response, we performed polarization-resolved measurements of bulk VOCl at $T=5$~K in the co-linear (XX) configuration [Fig.~\ref{fig:fig3}(a-d)]. 
The corresponding polar plots [Fig.~\ref{fig:fig3}(e-p)] reveal a pronounced mode-selective evolution of the dominant polarization directions. 
For the $\mathrm{A}_{\mathrm{g}}^1$ mode, the intensity maximum shifts from $32^\circ$ at 1.96~eV to $119^\circ$ at 2.21~eV, remaining near this direction at higher excitation energies. 
In contrast, the $\mathrm{A}_{\mathrm{g}}^3$ mode retains its initial polarization direction between 1.96~eV and 2.21~eV ($33^\circ$ and $25^\circ$, respectively), before switching to approximately $120^\circ$ at 2.41~eV. 
Remarkably, the $\mathrm{A}_{\mathrm{g}}^2$ mode maintains its preferred orientation near $123^\circ$ throughout the investigated energy range. 
Importantly, the $\mathrm{A}_{\mathrm{g}}^1$ and $\mathrm{A}_{\mathrm{g}}^3$ modes exhibit nearly $90^\circ$ polarization switching in distinct excitation-energy intervals, whereas $\mathrm{A}_{\mathrm{g}}^2$ does not switch. 
The reduced polarization contrast at 3.06~eV makes the precise orientation of some intensity maxima less well determined. 
Complementary cross-linear (XY) measurements are presented in Section S7 of the SI. 
Their four-lobed patterns are invariant under $90^\circ$ rotation and therefore cannot distinguish switching between orthogonal polarization axes.

To describe this behavior, we employ an effective Raman tensor with complex, excitation-energy-dependent diagonal elements $R_{aa}^{\mu}$ and $R_{bb}^{\mu}$, where $\mu$ denotes the phonon mode~\cite{Pimenta2021,Resende2021,Han2022BP,Mondal2025}. 
In the diagonal approximation, the polarization-dependent Raman intensity in the XX configuration is expressed as
\begin{equation}
I_{\parallel}^{\mu}(\theta_{\mathrm{lab}})\propto \left| R_{aa}^{\mu}\cos^2\vartheta+ R_{bb}^{\mu}\sin^2\vartheta \right|^2,
\label{eq:Raman_Ag}
\end{equation}
where $\vartheta=\theta_{\mathrm{lab}}-\theta_0$, with $\theta_{\mathrm{lab}}$ denoting the laboratory polarization angle and $\theta_0$ the fixed angular offset between the laboratory reference and the effective in-plane axes for a given sample orientation.
This diagonal form is symmetry-allowed for the $\mathrm{A}_{\mathrm{g}}$ modes in the orthorhombic phase and is employed as a minimal effective approximation in the low-temperature monoclinic phase (Section S8 of the SI).
The relative magnitudes and phases of the complex tensor elements determine the polarization response. 
Within this approximation, switching of the dominant polarization axis occurs when the relative magnitudes of the two tensor components reverse. 
Indeed, the fitted ratio $|R_{aa}^{\mu}/R_{bb}^{\mu}|$ decreases from 2.27 to 0.56 between 1.96~eV and 2.21~eV for $\mathrm{A}_{\mathrm{g}}^1$, and from 2.00 to 0.44 between 2.21~eV and 2.41~eV for $\mathrm{A}_{\mathrm{g}}^3$, whereas it remains below unity for $\mathrm{A}_{\mathrm{g}}^2$ (Section S8 of the SI). The symmetry considerations and assumptions underlying this effective tensor description are discussed in Section S8 of the SI.

The observed mode selectivity suggests that distinct phonon modes respond differently to electronic resonances. 
Under resonant conditions, the Raman tensor depends on the energies of intermediate electronic states, optical transition matrix elements, and mode-specific electron–phonon coupling~\cite{loudon1965theory,cardona2005resonance,vamivakas2006exciton}. 
Consequently, changes in excitation energy can modify the relative amplitudes and phases of the tensor elements differently for individual phonons. Notably, the switching of $\mathrm{A}_{\mathrm{g}}^1$ between 1.96~eV and 2.21~eV occurs near the optical absorption feature at approximately 2.1~eV, whereas the switching of $\mathrm{A}_{\mathrm{g}}^3$ between 2.21~eV and 2.41~eV coincides with the spectral region of increasing absorption around 2.4~eV [Fig.~\ref{fig:fig2}(b)]. 
These correlations are consistent with mode-dependent resonant electron–phonon interactions, although the individual electronic resonances cannot be uniquely identified from the present measurements. 
Furthermore, anisotropic optical propagation effects may contribute to the measured polarization response and have not been quantitatively separated from the intrinsic Raman tensor.

To examine whether the switching depends on magnetic ordering or structural symmetry, we performed analogous measurements at $T=300$~K (Section S9 of the SI). 
The same qualitative mode-selective switching is observed in the orthorhombic paramagnetic phase, indicating that long-range antiferromagnetic order and the accompanying monoclinic distortion are not required for the effect. Similar polarization-switching signatures are also observed in an approximately 80-nm-thick exfoliated VOCl flake at $T=5$~K (Section S10 of the SI). 
These observations demonstrate that the characteristic response is not restricted to bulk crystals or a particular magnetic phase, supporting an excitation-energy-dependent, mode-selective Raman response in layered VOCl.

%XXXXXXXXXXXXXXXXXXXXXXXX        SUMMARY
%\section{Summary\label{sec:Summary}}

In summary, we have demonstrated excitation-energy-dependent, mode-selective Raman polarization switching in the layered Mott insulator VOCl. 
By tuning the excitation photon energy, the dominant polarization directions of the $\mathrm{A}_{\mathrm{g}}^1$ and $\mathrm{A}_{\mathrm{g}}^3$ phonons switch by nearly $90^\circ$ in distinct energy intervals, while the $\mathrm{A}_{\mathrm{g}}^2$ mode retains the same orientation. 
Optical absorption measurements and complex Raman-tensor analysis suggest that this behavior is associated with mode-dependent resonant electron–phonon interactions, although the contributions of individual electronic transitions and anisotropic optical propagation remain unresolved. 
The switching persists in both antiferromagnetic and paramagnetic phases and is also observed in an exfoliated VOCl flake, indicating that long-range magnetic ordering and the accompanying monoclinic distortion are not prerequisites for the effect. 
These findings establish excitation-energy tuning as a means of selectively modifying the polarized Raman response of individual phonon modes in layered materials.

\section*{Acknowledgments \label{Acknowledgements}}
We thank Marcus Ekholm for the fruitful discussions. The work has been supported by the National Science Centre, Poland (grant no. 2023/50/O/ST3/00310).
I. Antoniazzi acknowledges financial support from the São Paulo Research Foundation (FAPESP), Grant No. 2026/06604-5.
Z.S. acknowledges support from project LUAUS25268 funded by the Ministry of Education, Youth and Sports (MEYS) of the Czech Republic. We gratefully acknowledge Polish high-performance computing infrastructure PLGrid (HPC Center: ACK Cyfronet AGH) for providing computer facilities and support within computational grant no. PLG/2026/019423

\section*{Author contributions \label{Author Contributions}}
M.R.M. initiated and supervised the project.
C.K.M. prepared the VOCl samples and carried out the AFM measurements.
C.K.M., I.A, and K.O.-P., performed the RS measurements.
T.W. performed the DFT calculations.
C.K.M., J.I., and A.W. measured the optical absorption spectra.
I.P. and Z.S. grew the VOCl crystals.
C.K.M., I.A., A.B., C.F., and M.R.M. analyzed the experimental data.
C.K.M. and M.R.M. wrote the manuscript with input from all co-authors.

\section*{Conflicts of interest}
There are no conflicts to declare.

\section*{Availability of Data and Materials}
The datasets generated and analyzed during the current study are publicly available at the following link: XXX.

\bibliographystyle{apsrev4-2}
\bibliography{biblio}

\newpage
\onecolumngrid
\include{ESI_arxiv}

\end{document}

%% file: ESI_arxiv.tex
\begin{center}

{\large\bfseries Supplementary Information:\\
Mode-Selective Raman Polarization Switching in the Layered Mott Insulator VOCl}

\vskip0.5\baselineskip

Chinmay K. Mohanty,$^{1,2}$ Igor Antoniazzi,$^{3}$ 
Tomasz Wo\'zniak,$^{1,4}$ Katarzyna Olkowska-Pucko,$^{2}$ 
Jakub Iwa\'nski,$^{1}$ Iva Plutnarov\'a,$^{5}$ 
Amit S. Pawbake,$^{2}$ Zdeněk Sofer,$^{5}$ 
Andrzej Wysmołek,$^{1}$ Adam Babi\'nski,$^{1}$ 
Clément Faugeras,$^{2}$ and Maciej R. Molas$^{1}$

\vskip0.5\baselineskip

{\small\itshape
$^{1}$ Faculty of Physics, University of Warsaw, 02-093 Warsaw, Poland\\
$^{2}$ Laboratoire National des Champs Magnétiques Intenses, CNRS, EMFL, Université Grenoble Alpes, Grenoble, France\\
$^{3}$ Department of Physics, Federal University of São Carlos, Brazil\\
$^{4}$ Institute of Theoretical Physics, Wrocław University of Science and Technology, Poland\\
$^{5}$ Department of Inorganic Chemistry, University of Chemistry and Technology Prague, Czech Republic
}

\end{center}

\renewcommand{\thefigure}{S\arabic{figure}}
\renewcommand{\thesection}{S\arabic{section}}
\renewcommand{\thetable}{S\arabic{table}}
\renewcommand{\theequation}{S\arabic{equation}}

\setcounter{figure}{0}
\setcounter{table}{0}
\setcounter{equation}{0}
\setcounter{section}{0}

%%%%%%%%%%%%%%%%%%%%% Methods
\section*{\NoCaseChange{Experimental and Computational Methods}}

\subsection*{Crystal Synthesis}
VOCl single crystals were grown by chemical vapor transport (CVT) using VCl$_3$ and V$_2$O$_3$ as starting materials. Stoichiometric amounts of VCl$_3$ (99\%, Strem, USA) and V$_2$O$_3$ (prepared by hydrazine reduction of NH$_4$VO$_3$, followed by annealing under a hydrogen atmosphere), corresponding to a total yield of 12~g of VOCl, were loaded into a quartz ampoule (30 $\times$ 250~mm). The ampoule was evacuated to high vacuum ($< 1 \times 10^{-3}$~Pa) using an oil diffusion pump equipped with a liquid nitrogen cold trap and subsequently flame-sealed using an oxygen--hydrogen torch.
The sealed ampoule was placed in a muffle furnace and gradually heated to 600~$^\circ$C over a period of five days to complete the initial solid-state reaction. Subsequently, the ampoule was transferred to a two-zone furnace for crystal growth. Initially, the source and growth zones were maintained at 700 and 850~$^\circ$C, respectively, for two days. The temperature gradient was then reversed, with the source zone maintained at 850~$^\circ$C and the growth zone at 750~$^\circ$C for 15 days to promote crystal growth. Finally, the furnace was cooled to room temperature, and the ampoule was opened inside an argon-filled glovebox.

\subsection*{Sample Fabrication}
For the Raman scattering measurements, a "300-$\mu$m"-thick bulk single crystal was placed on a Si/SiO$_2$ substrate with a 285~nm-thick SiO$_2$ layer. 
A thick VOCl flake was prepared by mechanical exfoliation from a bulk single crystal using a polydimethylsiloxane (PDMS) stamp and transferred onto a Si/SiO$_2$ substrate with a 285~nm-thick SiO$_2$ layer. 
The thickness of the exfoliated flake was determined by atomic force microscopy (AFM) using a Bruker Dimension Icon system equipped with a NanoScope VI controller. 
AFM measurements were performed in PeakForce Tapping mode under ambient conditions using a silicon probe (RFESP-75).

For absorption measurements, the VOCl single crystal was mounted on a copper plate containing a 1 mm-diameter
aperture.

%Raman scattering
\subsection*{Raman Scattering Spectroscopy}
Raman scattering (RS) measurements were performed using diode lasers with wavelengths of $\lambda = 405$~nm (3.06~eV), $\lambda = 515$~nm (2.41~eV), and $\lambda = 561$~nm (2.21~eV), as well as a He-Ne laser ($\lambda = 633$~nm, 1.96~eV).
The excitation beam was focused on the sample using a 50$\times$ long-working-distance objective with a numerical aperture of NA = 0.55,
resulting in a spot diameter of approximately 1~$\mu$m.
The excitation power at the sample was kept at approximately 500~$\mu$W to minimize local laser heating.
The scattered light was collected in backscattering geometry through the same objective, dispersed by a 0.75~m spectrometer
equipped with an 1800~grooves/mm grating, and detected using a liquid-nitrogen-cooled CCD camera.
The laser lines were suppressed before entering the spectrometer using long-pass filters with cut-off wavelengths of 405, 515, 561, and 633~nm.
Polarization-resolved Raman scattering (RS) measurements were performed in both co-linear (XX) and cross-linear (XY) configurations, corresponding to parallel and perpendicular orientations of the incident and detected polarization directions, respectively. To investigate the in-plane anisotropy of the Raman response, half-wave plates placed in the excitation and detection paths were rotated simultaneously to vary the incident and analyzed scattered-light polarizations while maintaining the XX or XY configuration.

%Absorbance
\subsection*{Optical Absorption Spectroscopy}
Optical absorption spectra of "300-$\mu$m" VOCl crystal were measured in the 350-850~nm range using a Cary 5000 UV-Vis-NIR spectrophotometer operating in double-beam mode.
Low-temperature measurements were performed at 5~K using an Oxford Instruments closed-cycle helium cryostat controlled by an ITC502 temperature controller.
To remove background contributions from the sample holder and the finite aperture, spectra were recorded both through the VOCl crystal and through an empty aperture of the same size.
The latter spectrum was subtracted from the former to obtain the absorbance 
of the VOCl crystal.

%Computational methods:
\subsection*{First-Principles Calculations}
DFT calculations were conducted in Vienna Ab initio Simulation Package~\cite{Kresse1993,Kresse1996CMS,Kresse1996PRB} with Projector Augmented Wave method~\cite{Blochl1994,Kresse1999}. 
Perdew–Burke–Ernzerhof (PBE) parametrization~\cite{PBE} of general gradients approximation to the exchange-correlation functional was used. An effective Hubbard correction $U_{eff}$=2 eV was added to 3d states of V. 
The plane waves basis cutoff energy was set to 500 eV and a 10$\times$11$\times$5 $\Gamma$-centered Monkhorst-Pack k-grid sampling \cite{Monkhorst1976} with Gaussian smearing with 0.01 eV was applied. The lattice vectors and atomic positions were optimized with $10^{-5}$ eV/\text{\AA} and 0.2 kbar criteria for the interatomic forces and stress tensor components, respectively. Grimme's D3 correction with Becke–Johnsondamping was applied to describe the interlayer vdW interactions~\cite{D3,D3BJ}. 
A 2$\times$2$\times$2 supercell was employed to host the in-plane magnetic moments in AFM order.
The phonon band structure and DOS were calculated within Parli\'nski-Li-Kawazoe method~\cite{Parlinski}, as implemented in Phonopy software~\cite{Phonopy}.

\newpage
%%%%%%%%%%%%%%%%%%%%%%%%%%%%%%%% Phonon density
\section{\NoCaseChange{Structural Parameters and Calculated Phonon Density of States of VOCl}} 

    \begin{figure*}[h]
    \centering
    \includegraphics[width=0.7\linewidth]{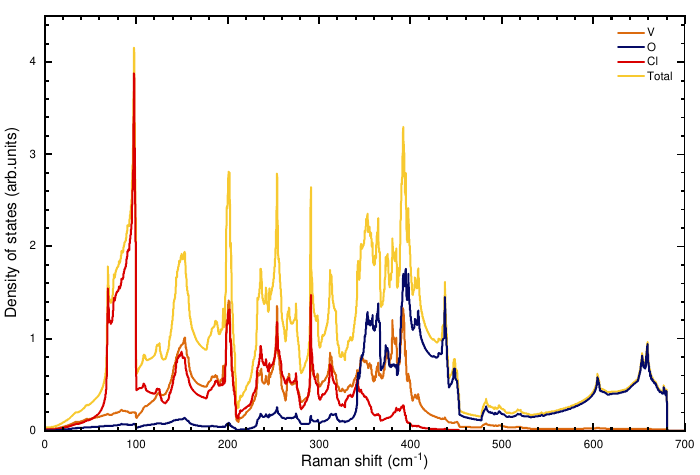}
    \caption{First-principles-calculated phonon density of states of bulk monoclinic VOCl.}
    \label{fig:s1}
    \end{figure*}

At room temperature, VOCl crystallizes in an orthorhombic structure (space group $\mathrm{Pmmn}$, No.~59; point group $\mathrm{D}_{2h}$). 
Below the antiferromagnetic transition temperature ($T{_\mathrm{N}}\approx80$ K), a small lattice distortion lowers the crystal symmetry to monoclinic (space group $\mathrm{P2/n}$, No.~13; point group $\mathrm{C}_{2h}$)~\cite{duan2026colossal,wang2022plane,amirabbasi2023lattice,komarek2009strong,schonleber2009phase}.

First-principles calculations were performed for the low-temperature monoclinic structure of bulk VOCl. The optimized lattice parameters of a=3.8066 \text{\AA}, b=3.3020 \text{\AA}, c=7.8935 \text{\AA}, and $\gamma=90.479^\circ$ are in good agreement with the experimental values of $a=3.7675$ Å, $b=3.2895$ Å, $c=7.8926$ Å, and $\gamma=90.212^\circ$~\cite{schonleber2009phase}.

Factor-group analysis yields the following decomposition of the optical phonons at the $\Gamma$ point:
$\Gamma=3\mathrm{A}_{\mathrm{g}}\oplus6\mathrm{B}_{\mathrm{g}}\oplus2\mathrm{A}_{\mathrm{u}}\oplus4\mathrm{B}_{\mathrm{u}}.$
The three $\mathrm{A}_{\mathrm{g}}$ and six $\mathrm{B}_{\mathrm{g}}$ modes are Raman active, whereas the remaining modes are infrared active.

Figure~\ref{fig:s1} presents the calculated phonon density of states (PDOS) of monoclinic bulk VOCl, including the total PDOS and contributions projected onto vanadium (V), oxygen (O), and chlorine (Cl) atoms. These results complement the phonon dispersion and atomic displacement patterns shown in Fig. 1 of the main text, providing further insight into the contributions of individual atomic species to the lattice vibrations.

\section{\NoCaseChange{Comparison of measured and calculated Raman frequencies}}

To further characterize the Raman-active phonon modes in VOCl, the experimentally measured Raman frequencies are compared with those obtained from the calculated phonon dispersion.
The comparison, summarized in Table~\ref{tab:S1}, includes the $\mathrm{A_g}$ and $\mathrm{B_g}$ modes observed in the Raman spectra. 
The calculated frequencies provide a basis for comparison with the experimental mode energies, although some deviations are observed between the two. 
This comparison complements the experimental mode assignments and provides additional insight into the lattice vibrational properties of VOCl.

\begin{table*}[htbp]
\centering
\caption{Comparison of experimentally measured and calculated Raman mode frequencies for VOCl.}
\label{tab:S1}
\begin{tabular}{l @{\hspace{20pt}} c @{\hspace{20pt}} c}
\hline\hline
Mode & Measured (cm$^{-1}$) & Calculated (cm$^{-1}$) \\
\hline
$\mathrm{B}_{\mathrm{g}}^1$ & 93.5 & 91.5 \\
$\mathrm{B}_{\mathrm{g}}^2$ & 135.5 & 149.0 \\
$\mathrm{A}_{\mathrm{g}}^1$ & 200.2 & 189.5 \\
$\mathrm{B}_{\mathrm{g}}^3$ & 247.7 & 231.6 \\
$\mathrm{B}_{\mathrm{g}}^4$ & 271.7 & 267.5 \\
$\mathrm{A}_{\mathrm{g}}^2$ & 383.1 & 367.0 \\
$\mathrm{A}_{\mathrm{g}}^3$ & 409.6 & 395.5 \\
$\mathrm{B}_{\mathrm{g}}^5$ & 462.2 & 478.0 \\
$\mathrm{B}_{\mathrm{g}}^6$ & 628.9 & 604.9 \\
\hline\hline
\end{tabular}
\end{table*}

\newpage

\section{\NoCaseChange{Raman-active phonon modes of VOCl for two scattering geometries}}

\begin{figure*}[h]
    \centering
    \includegraphics[width=0.8\linewidth]{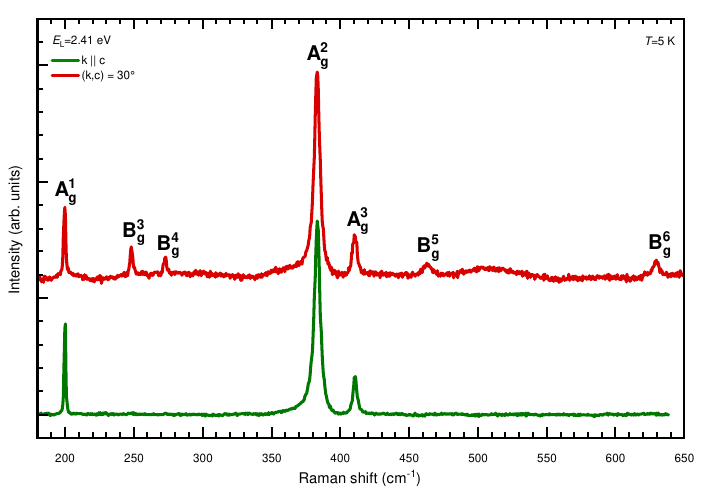}
\caption{Raman spectra of bulk VOCl measured at $T = 5$ K in the perpendicular configuration (green curve) and with a tilt angle of $30^\circ$ between the light propagation direction and the normal to the crystal surface (red curve).}
\label{fig:s2}
\end{figure*}

To further investigate the Raman-active phonon modes, we tilted the VOCl crystal with respect to the light propagation direction and measured RS spectra at $T = 5$ K using an excitation energy of 2.41 eV as shown in Fig.~\ref{fig:s2}. 
At $(\mathbf{k},\mathbf{c}) = 30^\circ$, the three $\textnormal{A}_{\textnormal{g}}$ modes remain at the same frequencies as those observed for $\mathbf{k} \parallel \mathbf{c}$, with the $\textnormal{A}_{\textnormal{g}}^2$ mode retaining its dominant intensity. 
In addition, four weak peaks emerge near 248~cm$^{-1}$, 273~cm$^{-1}$, 463~cm$^{-1}$, and 630~cm$^{-1}$, which are assigned to the $\textnormal{B}_{\textnormal{g}}^3$, $\textnormal{B}_{\textnormal{g}}^4$, $\textnormal{B}_{\textnormal{g}}^5$, and $\textnormal{B}_{\textnormal{g}}^6$ modes, respectively. 
The activation of these modes upon tilting the sample indicates that Raman scattering from phonons at the $Z$ point of the Brillouin zone becomes allowed, similar to the behavior observed in other orthorhombic van der Waals magnets, such as CrSBr~\cite{pawbake2025magnetic}.

\newpage

%%%%%%%%%%%%%%%%%%%%%%%%%%%%% Polarization 300 K
\section{\NoCaseChange{Excitation-energy-dependent Raman scattering in bulk VOCl at 300 K}}

    \begin{figure*}[h]
    \centering
        \includegraphics[width=1\linewidth]{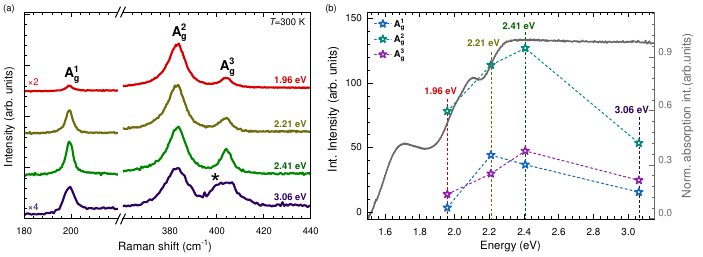}
        \caption{
    Excitation-energy-dependent Raman scattering in bulk VOCl at $T=300$ K. 
    (a) Raman spectra measured using excitation energies of 1.96, 2.21, 2.41, and 3.06 eV and a laser power of 500 $\mu$W. 
    The spectra are vertically offset for clarity, with those recorded at 1.96 and 3.06 eV multiplied by factors of 2 and 4, respectively. The asterisk marks an additional spectral feature near the $\mathrm{A}_{\mathrm{g}}^3$ mode under 3.06 eV excitation.
    (b)Integrated intensities of the $\mathrm{A}_{\mathrm{g}}^1$, $\mathrm{A}_{\mathrm{g}}^2$, and $\mathrm{A}_{\mathrm{g}}^3$ modes (symbols, left axis), together with the normalized optical absorption spectrum measured at $T = 300$ K (gray curve, right axis). Vertical dashed lines indicate the excitation energies used for the Raman measurements.
    }
    \label{fig:s3}
    \end{figure*}

To examine whether the excitation-energy-dependent Raman response observed at 5~K persists at room temperature, we measured Raman scattering (RS) spectra of a bulk VOCl single crystal at $T=300$~K using excitation energies of 1.96~eV, 2.21~eV, 2.41~eV, and 3.06~eV [Fig.~\ref{fig:s3}(a)]. 
The three $\mathrm{A}_{\mathrm{g}}$ phonon modes are detected at all four excitation energies, consistent with previous reports on VOCl crystals~\cite{wang2021atomic,wang2021spin}. 
The Raman signal is particularly strong under 2.21~eV and 2.41~eV excitation, while weaker responses are observed at 1.96~eV and 3.06~eV. 
A weak additional spectral feature appears near the $\mathrm{A}_{\mathrm{g}}^3$ mode under 3.06~eV excitation [asterisk in Fig.~\ref{fig:s3}(a)].
As no corresponding
phonon mode can be unambiguously identified
in the calculated dispersion, its origin remains unresolved.

The integrated intensities of the three modes, obtained from Lorentzian fits to the Raman spectra, are shown in Fig.~\ref{fig:s3}(b), together with the optical absorption spectrum measured at room temperature. All three modes exhibit a nonmonotonic excitation-energy dependence, with intensities increasing between 1.96~eV and 2.21-2.41~eV and decreasing again at 3.06~eV. 
Among the investigated excitation energies, the $\mathrm{A}_{\mathrm{g}}^1$ mode displays its highest intensity at 2.21~eV, whereas the $\mathrm{A}_{\mathrm{g}}^2$ and $\mathrm{A}_{\mathrm{g}}^3$ modes are strongest at 2.41~eV. 
The decrease at 3.06~eV is generally less pronounced than at 5~K.

The enhancement occurs in the spectral region containing absorption features near 1.71~eV and 2.09~eV and a pronounced increase in absorption around 2.32~eV. 
This qualitative correspondence between optical absorption and Raman enhancement, also observed at 300~K, therefore persists in the orthorhombic paramagnetic phase of VOCl. 
The similarity suggests that the excitation-energy-dependent enhancement is not exclusively associated with antiferromagnetic ordering or the monoclinic distortion of the low-temperature phase.

\newpage
%%%%%%%%%%%%%%%% Optical and AFM FLAKE
\section{\NoCaseChange{Optical and AFM characterization of the investigated VOCl flake}}

    \begin{figure*}[h]
    \centering
    \includegraphics[width=1\linewidth]{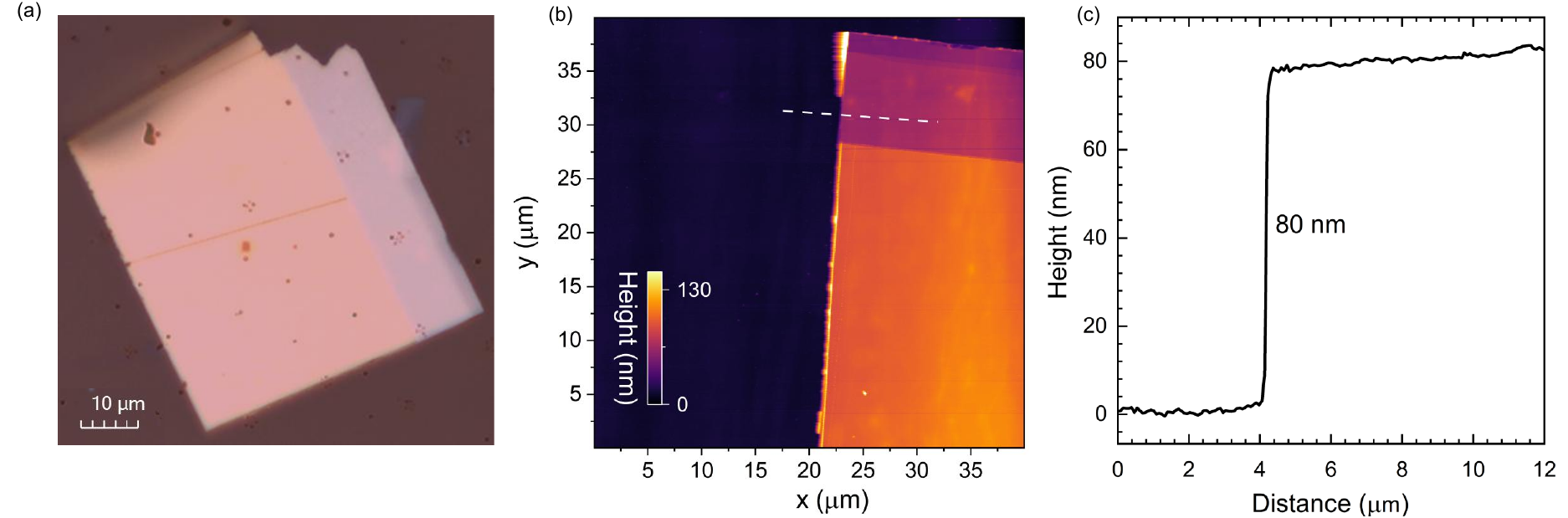}
     \caption{
    Optical and atomic force microscopy (AFM) characterization of an exfoliated VOCl flake. 
    (a) Optical micrograph of the investigated flake.
    (b) AFM topographic image with the dashed line indicating the position of the height profile shown in (c). 
    (c) Height profile across the flake edge, revealing a thickness of approximately 80 nm.}
    \label{fig:s4}
    \end{figure*}

Figure~\ref{fig:s4}(a) shows an optical micrograph of the exfoliated VOCl flake investigated in the Raman measurements, while Fig.~\ref{fig:s4}(b) presents its atomic force microscopy (AFM) topography. 
The height profile acquired along the dashed line in Fig.~\ref{fig:s4}(b) is shown in Fig.~\ref{fig:s4}(c). The measured step height is approximately 80~nm, which we take as the thickness of the flake.

\newpage
%%%%%%%%%%%%%%%%%%%%%%%% Excitation flake
\section{\NoCaseChange{Excitation-energy-dependent Raman scattering in exfoliated VOCl}}

    \begin{figure*}[h]
    \centering
    \includegraphics[width=.8\linewidth]{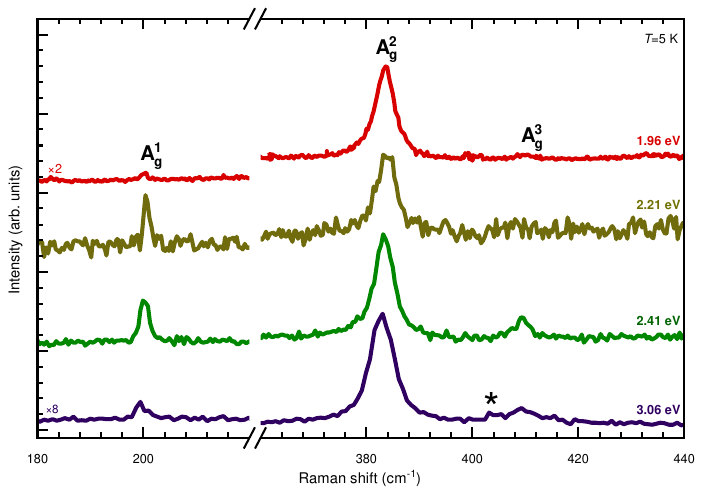}
    \caption{
    Excitation-energy-dependent Raman scattering in an approximately 80-nm-thick exfoliated VOCl flake at $T=5$ K. 
    Raman spectra measured using excitation energies of 1.96, 2.21, 2.41, and 3.06 eV and a laser power of 500 $\mu$W.
    The spectra are vertically offset for clarity, with those recorded at 1.96 and 3.06 eV multiplied by factors of 2 and 8, respectively.
    The asterisk marks an additional spectral feature near the $\mathrm{A}_{\mathrm{g}}^3$ mode under 3.06 eV excitation.
    }
    \label{fig:s5}
    \end{figure*}

To examine whether the excitation-energy-dependent Raman response observed in bulk VOCl persists in a thinner sample, we measured Raman spectra of the approximately 80-nm-thick exfoliated flake at $T=5$~K using excitation energies of 1.96~eV, 2.21~eV, 2.41~eV, and 3.06~eV, as shown in Fig.~\ref{fig:s5}. 
The three $\mathrm{A}_{\mathrm{g}}$ modes identified in the bulk crystal are also observed in the exfoliated flake at all four excitation energies.
Similar excitation-energy-dependent Raman features have also been reported in exfoliated CrI$_3$, highlighting the persistence of resonant Raman scattering in reduced-dimensional systems~\cite{kipczak2026strong}.

The Raman intensities exhibit a qualitatively similar excitation-energy dependence to that measured in the bulk crystal, with stronger responses at 2.21~eV and 2.41~eV and weaker signals at 1.96~eV and 3.06~eV. 
An additional spectral feature is also visible near the $\mathrm{A}_{\mathrm{g}}^3$ mode under 3.06~eV excitation (asterisk in Fig.~\ref{fig:s5}). Its microscopic origin remains unresolved. 
These observations indicate that the characteristic nonmonotonic excitation-energy dependence is preserved upon reducing the VOCl thickness to approximately 80~nm, although thickness-dependent optical effects may influence the absolute Raman intensities.

\newpage
%%%%%%%%%%%%%%%%%%%%%%%% Cross-linear
\section{\NoCaseChange{Energy-dependent cross-linear measurement in VOCl }} 

    \begin{figure*}[h]
    \subfloat{}%
    \centering
    \includegraphics[width=1\linewidth]{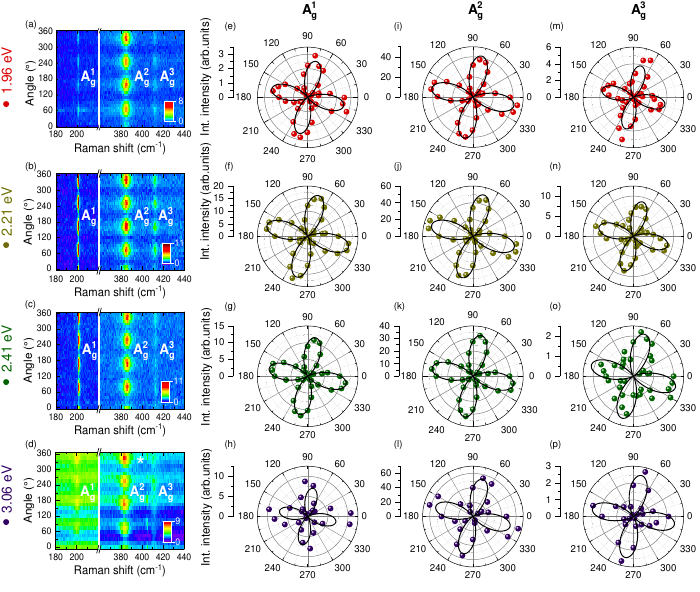}
    \caption{
   Excitation-energy-dependent Raman polarization response of bulk VOCl at $T=5$ K in the cross-linear (XY) configuration. 
   (a–d) False-color maps of Raman spectra recorded as a function of the laboratory polarization angle $\theta_{\mathrm{lab}}$ at excitation energies of 1.96, 2.21, 2.41, and 3.06 eV, respectively. 
   (e–h), (i–l), and (m–p) Corresponding polar plots of the integrated Raman intensities of the $\mathrm{A}_{\mathrm{g}}^{1}$, $\mathrm{A}_{\mathrm{g}}^{2}$, and $\mathrm{A}_{\mathrm{g}}^{3}$ modes, respectively.
Black curves represent fits to the polarization-dependent Raman intensities.
        }
    \label{fig:s6}
    \end{figure*}

Fig.~\ref{fig:s6}(a)-(d) shows false-color maps of the Raman scattering (RS) spectra measured on a bulk single crystal at $T = 5$~K using different excitation energies ($E_L = 1.96$~eV, $2.21$~eV, $2.41$~eV, and $3.06$~eV) in the cross-linear (XY) configuration. 
To analyze the polarization dependence, we extracted the integrated intensities of the $\mathrm{A}_{\mathrm{g}}^1$, $\mathrm{A}_{\mathrm{g}}^2$, and $\mathrm{A}_{\mathrm{g}}^3$ modes and plotted them as a function of the polarization angle in Fig.~\ref{fig:s6}(e)-(p). 
The solid lines represent fits to the experimental data using the expression for the cross-linear (XY) Raman scattering intensity~\cite{Pimenta2021}:
\begin{equation}
I_{\perp}^{\mu}(\theta_{\mathrm{lab}})
\propto
\left[
|R_{aa}^{\mu}|^2+
|R_{bb}^{\mu}|^2
-2|R_{aa}^{\mu}||R_{bb}^{\mu}|
\cos(\Delta\varphi_\mu)
\right]
\sin^2\vartheta\cos^2\vartheta,
\label{eq:S1}
\end{equation}
where $\vartheta=\theta_{\mathrm{lab}}-\theta_0$ and $\Delta\varphi_\mu= \varphi_b^\mu-\varphi_a^\mu$ is the relative phase between the complex
diagonal Raman tensor elements.
The same angular offset $\theta_0$ is used for the XX and XY configurations of a given sample.

All three modes exhibit a four-fold pattern with a period of $90^\circ$ at all excitation energies, with maxima at four angles separated by $90^\circ$.
A rotation of the pattern by $90^\circ$ maps each maximum onto the position of the adjacent maximum, leaving the overall pattern unchanged. 
Consequently, a $90^\circ$ rotation of the dominant polarization direction, as observed in the XX configuration, cannot be distinguished in the XY configuration.
In contrast, the XX configuration distinguishes the relative intensities along the two orthogonal in-plane directions, allowing the dominant polarization axis to be identified.
For this reason, the analysis of polarization switching presented in the main text is based on the XX data.

\newpage
%%%%%%%%%%%%%%%%%%%%%% Relative Raman tensor 
\section{\NoCaseChange{Raman Tensor Symmetry and Excitation-Energy-Dependent Tensor Components}}

At room temperature, VOCl crystallizes in the orthorhombic phase with $\mathrm{D}_{2h}$ point-group symmetry. 
For the fully symmetric $\mathrm{A}_{\mathrm{g}}$ phonon modes, the symmetry-allowed Raman tensor is diagonal:
\begin{equation}
\hat{R}_{\mathrm{ortho}}^{\mu} =
\begin{pmatrix}
R_{aa}^{\mu} & 0 & 0\\
0 & R_{bb}^{\mu} & 0\\
0 & 0 & R_{cc}^{\mu}
\end{pmatrix}.
\end{equation}

Below the antiferromagnetic transition, VOCl adopts a monoclinic structure with $\mathrm{C}_{2h}$ point-group symmetry.
For the monoclinic setting with the unique axis along $c$, the corresponding $\mathrm{A}_{\mathrm{g}}$ Raman tensor takes the more general form
\begin{equation}
\hat{R}_{\mathrm{mono}}^{\mu} =
\begin{pmatrix}
R_{aa}^{\mu} & R_{ab}^{\mu} & 0\\
R_{ab}^{\mu} & R_{bb}^{\mu} & 0\\
0 & 0 & R_{cc}^{\mu}
\end{pmatrix},
\end{equation}
where the tensor is expressed in an orthonormal Cartesian basis approximately aligned with the crystallographic directions.

Although the monoclinic distortion is small ($\gamma\simeq90.212^\circ$), the off-diagonal component $R_{ab}^{\mu}$ is symmetry-allowed and cannot be assumed negligible solely on the basis of the lattice distortion.

For a consistent phenomenological description of the polarization measurements in both structural phases, we employ an effective
diagonal Raman tensor with complex, excitation-energy-dependent elements.
This form is imposed by symmetry for $\mathrm{A}_{\mathrm{g}}$ modes in the orthorhombic phase, whereas it represents a simplifying approximation in the
monoclinic phase.

Within this effective diagonal-tensor approximation, the XX intensity is expressed as
\begin{equation}
I_{\parallel}^{\mu}(\theta_{\mathrm{lab}})\propto |R_{aa}^{\mu}|^{2}\cos^{4}\vartheta + |R_{bb}^{\mu}|^{2}\sin^{4}\vartheta + 2|R_{aa}^{\mu}||R_{bb}^{\mu}|\cos(\Delta\varphi_{\mu})\cos^{2}\vartheta\sin^{2}\vartheta,
\label{eq:S4}
\end{equation}

The resulting XX intensity follows the diagonal-tensor expression introduced in the main text, with $\vartheta=\theta_{\mathrm{lab}}-\theta_0$
accounting for the angular offset between the laboratory reference and the effective in-plane axes.
For a fixed sample orientation, $\theta_0$ is taken to be common to all phonon modes and excitation energies, whereas a separately mounted flake may have a different offset.
Both the relative magnitudes and phases of the tensor elements determine the angular polarization response.

The experimental polarization-resolved Raman data measured in XX and XY configurations were fitted simultaneously using the corresponding intensity expressions given in Eq.~\eqref{eq:S1} and Eq.~\eqref{eq:S4}.
A common set of effective diagonal Raman tensor parameters, including $|R_{aa}^{\mu}|$, $|R_{bb}^{\mu}|$, and the relative phase $\Delta\varphi_{\mu}$, was used for both polarization configurations.
The resulting fitting parameters and their uncertainties are summarized in  Table~\ref{tab:S1}.

The fitted tensor components should be regarded as effective parameters because anisotropic optical propagation effects have not been independently quantified. 
In particular, their absolute magnitudes at different excitation energies should not be directly interpreted as intrinsic Raman scattering
efficiencies.

The fitted ratios $|R_{aa}^{\mu}/R_{bb}^{\mu}|$, summarized in Table~\ref{tab:S2}, exhibit distinct excitation-energy dependencies for the three phonon modes.
For $\mathrm{A}_{\mathrm{g}}^1$, the ratio decreases from 2.27~eV at 1.96~eV to 0.56 at 2.21~eV and 0.29 at 2.41~eV, indicating a reversal of the dominant effective tensor component between 1.96~eV and 2.21~eV. 
For $\mathrm{A}_{\mathrm{g}}^3$, a corresponding reversal occurs between 2.21~eV and 2.41~eV, where the ratio decreases from 2.00 to 0.44.
In contrast, $|R_{aa}^{\mu}/R_{bb}^{\mu}|$ remains below unity for $\mathrm{A}_{\mathrm{g}}^2$ throughout the investigated excitation-energy range, consistent with the absence of polarization switching for this mode.

At 3.06~eV, the fitted ratios for $\mathrm{A}_{\mathrm{g}}^1$ and $\mathrm{A}_{\mathrm{g}}^3$ are 0.62 and 0.84, respectively, approaching unity and indicating comparable magnitudes of the two diagonal tensor elements. 
Consequently, the identification of the dominant polarization axis becomes particularly sensitive to experimental uncertainties and the assumptions of the effective tensor model.

\begin{table}[ht]
\centering
\caption{Fitted magnitudes of the effective diagonal Raman tensor components,
their ratios, and the relative phase $\Delta\varphi_\mu$ between the complex
tensor elements for the $\mathrm{A}_{\mathrm{g}}^1$,
$\mathrm{A}_{\mathrm{g}}^2$, and $\mathrm{A}_{\mathrm{g}}^3$ modes at different
excitation energies. The fitting uncertainties are given after the $\pm$
symbols.}
\label{tab:S2}
\small
\setlength{\tabcolsep}{5pt}
\begin{tabular}{c|c|c|c|c|c}
\hline\hline
$E_L$ (eV) & Mode
& $|R_{aa}^{\mu}|$
& $|R_{bb}^{\mu}|$
& $|R_{aa}^{\mu}/R_{bb}^{\mu}|$
& $\Delta\varphi_\mu$ ($^\circ$) \\
\hline
1.96 & $\mathrm{A}_{\mathrm{g}}^1$
& $2.700 \pm 0.023$ & $1.190 \pm 0.052$ & $2.27 \pm 0.10$ & $103.9 \pm 2.8$ \\

     & $\mathrm{A}_{\mathrm{g}}^2$
& $4.32 \pm 0.15$ & $11.92 \pm 0.06$ & $0.363 \pm 0.013$ & $92.8 \pm 1.9$ \\

     & $\mathrm{A}_{\mathrm{g}}^3$
& $3.821 \pm 0.028$ & $0.57 \pm 0.19$ & $6.7 \pm 2.3$ & $95.8 \pm 7.2$ \\
\hline
2.21 & $\mathrm{A}_{\mathrm{g}}^1$
& $3.316 \pm 0.058$ & $5.883 \pm 0.033$ & $0.564 \pm 0.010$ & $122.9 \pm 1.7$ \\

     & $\mathrm{A}_{\mathrm{g}}^2$
& $5.66 \pm 0.19$ & $14.93 \pm 0.07$ & $0.379 \pm 0.013$ & $72.3 \pm 2.1$ \\

     & $\mathrm{A}_{\mathrm{g}}^3$
& $6.053 \pm 0.045$ & $3.020 \pm 0.091$ & $2.004 \pm 0.062$ & $73.3 \pm 2.4$ \\
\hline
2.41 & $\mathrm{A}_{\mathrm{g}}^1$
& $1.801 \pm 0.066$ & $6.297 \pm 0.019$ & $0.286 \pm 0.010$ & $99.7 \pm 1.5$ \\

     & $\mathrm{A}_{\mathrm{g}}^2$
& $5.02 \pm 0.10$ & $15.93 \pm 0.03$ & $0.315 \pm 0.007$ & $22.9 \pm 3.9$ \\

     & $\mathrm{A}_{\mathrm{g}}^3$
& $2.304 \pm 0.080$ & $5.263 \pm 0.035$ & $0.44 \pm 0.02$ & $349.1 \pm 28.1$ \\
\hline
3.06 & $\mathrm{A}_{\mathrm{g}}^1$
& $1.733 \pm 0.189$ & $2.817 \pm 0.118$ & $0.62 \pm 0.07$ & $46.3 \pm 24.0$ \\

     & $\mathrm{A}_{\mathrm{g}}^2$
& $5.125 \pm 0.237$ & $9.038 \pm 0.128$ & $0.57 \pm 0.03$ & $91.8 \pm 5.8$ \\

     & $\mathrm{A}_{\mathrm{g}}^3$
& $2.668 \pm 0.079$ & $3.195 \pm 0.067$ & $0.84 \pm 0.03$ & $70.2 \pm 5.875$  \\
\hline\hline
\end{tabular}
\end{table}

\newpage
%%%%%%%%%%%%%%%%%%%%% Polarization 300 K
\section{\NoCaseChange{Excitation-energy-dependent co-linear measurement in bulk VOCl at 300 K}} 

    \begin{figure*}[h]
    \subfloat{}%
     \centering
     \includegraphics[width=1\linewidth]{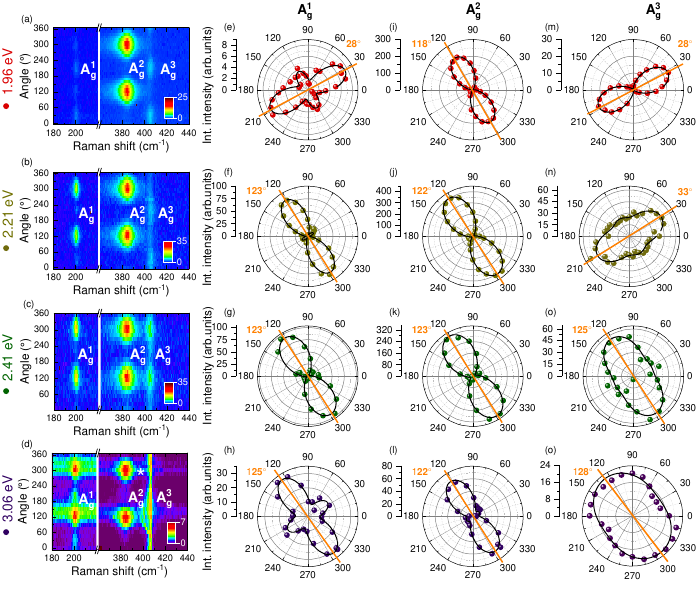}
     \caption{
    Excitation-energy-dependent Raman polarization response of bulk VOCl at $T=300$ K in the co-linear (XX) configuration. 
    (a–d) False-color maps of Raman spectra recorded as a function of the laboratory polarization angle $\theta_{\mathrm{lab}}$ at excitation energies of 1.96, 2.21, 2.41, and 3.06 eV, respectively. 
    (e–h), (i–l), and (m–p) Corresponding polar plots of the integrated Raman intensities of the $\mathrm{A}{\mathrm{g}}^1$, $\mathrm{A}{\mathrm{g}}^2$, and $\mathrm{A}_{\mathrm{g}}^3$ modes, respectively. 
    Black curves represent fits to the polarization-dependent Raman intensities. 
    The indicated angles denote the orientations of the intensity maxima relative to the laboratory reference axis.
        }
    \label{fig:s7}
    \end{figure*}

To further examine the excitation-energy-dependent polarization response at room temperature, we measured the polarization-resolved Raman spectra of a bulk VOCl single crystal at $T = 300$ K, as shown in Fig.~\ref{fig:s7}. 
The polar plots reveal distinct excitation-energy-dependent behaviors for the three Raman-active modes. For the $\mathrm{A_g^1}$ mode, the intensity maximum shifts from approximately $28^\circ$ at $E_L = 1.96$ eV to $123^\circ$ at $E_L = 2.21$ eV and remains close to this orientation at $2.41$ and $3.06$ eV (approximately $125^\circ$).
The $\mathrm{A_g^3}$ mode exhibits a comparable evolution, with its intensity maximum remaining near $28^\circ$ at $E_L = 1.96$ and $33^\circ$ at $E_L = 2.21$ eV, shifting to approximately $125^\circ$ at $2.41$ eV, and reaching approximately $128^\circ$ at $3.06$ eV. In contrast, the $\mathrm{A_g^2}$ mode maintains an intensity maximum close to $118$-$123^\circ$ across all excitation energies, showing no comparable polarization switching.
The small angular deviations of approximately $4$--$5^\circ$ observed at $1.96$~eV relative to $2.21$~eV and $2.41$~eV are attributed to instrumental alignment uncertainties and do not affect the overall observation of pronounced, excitation-dependent polarization switching of approximately $90^\circ$.

Notably, the characteristic polarization behavior persists across the two temperature regimes, despite the different magnetic and structural phases of VOCl.
At 5 K, VOCl is in the monoclinic antiferromagnetic phase, whereas at 300 K it is in the orthorhombic paramagnetic phase.
These observations indicate that long-range antiferromagnetic ordering and the associated monoclinic distortion are not prerequisites for the observed polarization switching, although possible magnetic or structural contributions to the Raman response cannot be excluded.

\newpage
%%%%%%%%%%%%%%%%%%%%%% Switching 5 K flake
\section{\NoCaseChange{Excitation-energy-dependent co-linear measurement in exfoliated VOCl at 5 K}}

    \begin{figure*}[h]
    \subfloat{}%
     \centering
    \includegraphics[width=1\linewidth]{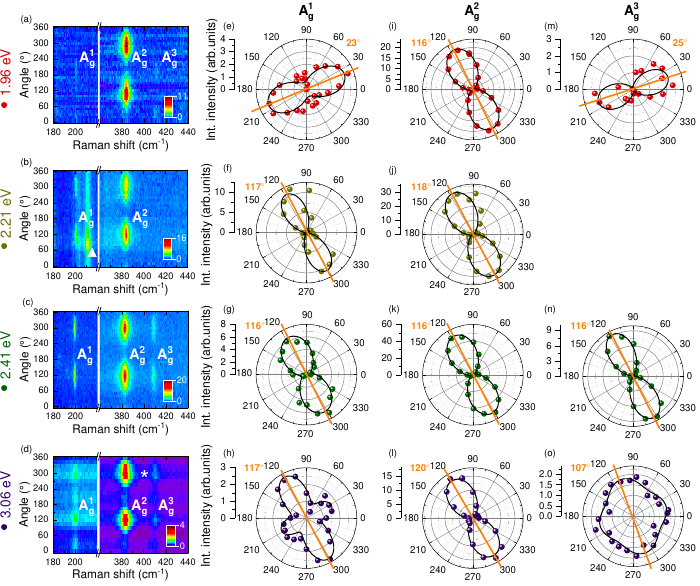}
    \caption{
    Excitation-energy-dependent Raman polarization response of an approximately 80-nm-thick exfoliated VOCl flake at $T=5$ K in the co-linear (XX) configuration. 
    (a–d) False-color maps of Raman spectra recorded as a function of the laboratory polarization angle $\theta_{\mathrm{lab}}$ at excitation energies of 1.96, 2.21, 2.41, and 3.06 eV, respectively. 
    (e–h), (i–l), and (m–o) Corresponding polar plots of the integrated Raman intensities of the $\mathrm{A}{\mathrm{g}}^1$, $\mathrm{A}{\mathrm{g}}^2$, and $\mathrm{A}_{\mathrm{g}}^3$ modes, respectively. 
    Black curves represent fits to the polarization-dependent Raman intensities. Orange lines indicate the orientations of the intensity maxima.
        }
        \label{fig:s8}
        \end{figure*}

To investigate whether the excitation-energy-dependent polarization response is preserved in exfoliated VOCl, we performed polarization-resolved Raman measurements on an approximately 80-nm-thick flake at $T = 5$ K, as shown in  Fig.~\ref{fig:s8}. 
The polar plots reveal a clear excitation-energy-dependent evolution of the polarization maxima. 
For the $\mathrm{A_g^1}$ mode, the intensity maximum lies at approximately $23^\circ$ at $E_L = 1.96$ eV and switches to approximately $116$-$117^\circ$ at $E_L = 2.21$ eV, $2.41$ eV, and $3.06$ eV.  
The $\mathrm{A_g^3}$ mode exhibits a comparable evolution, with its intensity maximum near $25^\circ$ at $E_L = 1.96$ eV, shifting to approximately $116^\circ$ at $E_L = 2.41$ eV and to approximately $107^\circ$ at $E_L = 3.06$ eV. In contrast, the $\mathrm{A_g^2}$ mode maintains an almost unchanged polarization orientation, with its intensity maximum remaining close to $116$-$120^\circ$ across the investigated excitation-energy range.
An additional spectral feature is observed under $E_L = 2.21$ eV excitation, as indicated by the arrow in Fig.~\ref{fig:s8}.
Since this feature cannot be assigned to any of the calculated phonon frequencies, we attribute it to a laser-related signal, most likely arising from additional emission lines of the laser source that are reflected or scattered within the optical setup. 
Therefore, this feature is not considered an intrinsic Raman-active phonon mode and is excluded from the polarization analysis.

These results demonstrate that the characteristic mode-selective Raman polarization response is also observed in an approximately 80-nm-thick
exfoliated VOCl flake. 
Measurements on additional thicknesses would be required to establish the thickness dependence of the switching behavior.
A similar excitation-energy-dependent polarization switching has also been reported for the layered antiferromagnet CrSBr, in samples ranging from a few layers to bulk\cite{Mondal2025}

%% file: biblio.bib
@article{D3,
author = {Grimme, Stefan and Antony, Jens and Ehrlich, Stephan and Krieg, Helge},
doi = {10.1063/1.3382344},
journal = {The Journal of Chemical Physics},
month = {mar},
number = {15},
pages = {154104},
title = {{A consistent and accurate ab initio parametrization of density functional dispersion correction (DFT-D) for the 94 elements H-Pu}},
url = {https://aip.scitation.org/doi/10.1063/1.3382344 https://aip.scitation.org/doi/pdf/10.1063/1.3382344},
volume = {132},
year = {2010}
}

@article{D3BJ,
author = {Grimme, Stefan and Ehrlich, Stephan and Goerigk, Lars},
title = {Effect of the damping function in dispersion corrected density functional theory},
journal = {Journal of Computational Chemistry},
volume = {32},
number = {7},
pages = {1456-1465},
doi = {https://doi.org/10.1002/jcc.21759},
url = {https://onlinelibrary.wiley.com/doi/abs/10.1002/jcc.21759},
year = {2011}
}

@article{Torres2023,
  title={Probing defects and spin-phonon coupling in {CrSBr} via resonant {Raman} scattering},
  author={Torres, Kierstin and Kuc, Agnieszka and Maschio, Lorenzo and Pham, Thang and Reidy, Kate and Dekanovsky, Lukas and Sofer, Zdenek and Ross, Frances M and Klein, Julian},
  journal={Adv. Func. Mater.},
  volume={33},
  pages={2211366},
  year={2023},
  doi={10.1002/adfm.202211366},
  url={https://doi.org/10.1002/adfm.202211366}
}

@article{Riccardi2026CrOCl,
  author  = {Riccardi, Tristan and Pawbake, Amit and Badola, Shalini and
             Petot, Floriant and Gr{\'e}maud, Beno{\^i}t and
             Sa{\'u}l, Andr{\'e}s and Singh, Kiran and
             Nair, Niranjana Renjith and Chemban, Rasmiya Shirin and
             Sofer, Zdenek and Coraux, Johann and Faugeras, Cl{\'e}ment},
  title   = {Magnetic Field Tuning of Modulated Magnetic Orders in
             {CrOCl} at the Two-Dimensional Limit},
  journal = {Small},
  year    = {2026},
  volume  = {22},
  number  = {60},
  pages   = {e75377},
  doi     = {10.1002/smll.75377}
}

@article{PBE,
author = {Perdew, John P and Burke, Kieron and Ernzerhof, Matthias},
doi = {10.1103/PhysRevLett.77.3865},
journal = {Physical Review Letters},
month = {mar},
number = {18},
pages = {3865--3868},
title = {{Generalized Gradient Approximation Made Simple}},
url = {https://link.aps.org/doi/10.1103/PhysRevLett.77.3865 https://journals.aps.org/prl/pdf/10.1103/PhysRevLett.77.3865 https://journals.aps.org/prl/abstract/10.1103/PhysRevLett.77.3865},
volume = {77},
year = {1996}
}

@article{Blochl1994,
  author  = {Bl{\"o}chl, P. E.},
  title   = {Projector augmented-wave method},
  journal = {Physical Review B},
  volume  = {50},
  number  = {24},
  pages   = {17953--17979},
  year    = {1994},
  doi     = {10.1103/PhysRevB.50.17953}
}

@article{Kresse1999,
  author  = {Kresse, G. and Joubert, D.},
  title   = {From ultrasoft pseudopotentials to the projector augmented-wave method},
  journal = {Physical Review B},
  volume  = {59},
  number  = {3},
  pages   = {1758--1775},
  year    = {1999},
  doi     = {10.1103/PhysRevB.59.1758}
}

@article{Kresse1993,
  author  = {Kresse, G. and Hafner, J.},
  title   = {Ab initio molecular dynamics for liquid metals},
  journal = {Physical Review B},
  volume  = {47},
  number  = {1},
  pages   = {558--561},
  year    = {1993},
  doi     = {10.1103/PhysRevB.47.558}
}

@article{Kresse1996CMS,
  author  = {Kresse, G. and Furthm{\"u}ller, J.},
  title   = {Efficiency of ab-initio total energy calculations for metals and semiconductors using a plane-wave basis set},
  journal = {Computational Materials Science},
  volume  = {6},
  number  = {1},
  pages   = {15--50},
  year    = {1996},
  doi     = {10.1016/0927-0256(96)00008-0}
}

@article{Kresse1996PRB,
  author  = {Kresse, G. and Furthm{\"u}ller, J.},
  title   = {Efficient iterative schemes for ab initio total-energy calculations using a plane-wave basis set},
  journal = {Physical Review B},
  volume  = {54},
  number  = {16},
  pages   = {11169--11186},
  year    = {1996},
  doi     = {10.1103/PhysRevB.54.11169}
}

@article{Monkhorst1976,
  author  = {Monkhorst, H. J. and Pack, J. D.},
  title   = {Special points for Brillouin-zone integrations},
  journal = {Physical Review B},
  volume  = {13},
  number  = {12},
  pages   = {5188--5192},
  year    = {1976},
  doi     = {10.1103/PhysRevB.13.5188}
}

@article{Phonopy,
author = {Togo, Atsushi and Tanaka, Isao},
doi = {10.1016/j.scriptamat.2015.07.021},
eprint = {1506.08498},
issn = {13596462},
journal = {Scripta Materialia},
month = {nov},
pages = {1--5},
publisher = {Acta Materialia Inc.},
title = {{First principles phonon calculations in materials science}},
url = {http://dx.doi.org/10.1016/j.scriptamat.2015.07.021 https://linkinghub.elsevier.com/retrieve/pii/S1359646215003127},
volume = {108},
year = {2015}
}

@article{Parlinski,
author = {Parlinski, K. and Li, Z. Q. and Kawazoe, Y.},
doi = {10.1103/PhysRevLett.78.4063},
issn = {0031-9007},
journal = {Physical Review Letters},
month = {may},
number = {21},
pages = {4063--4066},
title = {{First-Principles Determination of the Soft Mode in Cubic {\textless}math display="inline"{\textgreater} {\textless}mrow{\textgreater} {\textless}msub{\textgreater} {\textless}mrow{\textgreater} {\textless}mi{\textgreater}ZrO{\textless}/mi{\textgreater} {\textless}/mrow{\textgreater} {\textless}mrow{\textgreater} {\textless}mn{\textgreater}2{\textless}/mn{\textgreater} {\textless}/mrow{\textgreater} {\textless}/msub{\textgreater} {\textless}/mrow{\textgreater} {\textless}/math{\textgreater}}},
url = {https://link.aps.org/doi/10.1103/PhysRevLett.78.4063},
volume = {78},
year = {1997}
}

@article{duan2026colossal,
  author = {Duan, Ruihuan and Zhu, Song and Xu, Xiaodong and Wu, Yao and Zhou, Sicheng and Mao, Xuan and Xu, Zhen and Chen, Wenduo and Lyu, Xiaodan and Huang, Youqiang and others},
  title = {{Colossal infrared nonlinear optical anisotropy in a 2D charge-transfer Mott insulator}},
  journal = {Light: Science \& Applications},
  volume = {15},
  number = {1},
  pages = {59},
  year = {2026},
  issn = {2047-7538},
  doi = {10.1038/s41377-025-02130-3},
  url = {https://www.nature.com/articles/s41377-025-02130-3},
}

@article{wang2022plane,
  author = {Wang, Ruijie and Cui, Qilong and Zhu, Wen and Niu, Yijie and Liu, Zhanfeng and Zhang, Lei and Wu, Xiaojun and Chen, Shuangming and Song, Li},
  title = {{In-plane optical anisotropy of two-dimensional VOCl single crystal with weak interlayer interaction}},
  journal = {Chinese Physics B},
  volume = {31},
  number = {9},
  pages = {096802},
  year = {2022},
  issn = {1674-1056},
  doi = {10.1088/1674-1056/ac7555},
  url = {https://cpb.iphy.ac.cn/article/doi/10.1088/1674-1056/ac7555},
}

@article{wang2021spin,
  author = {Wang, Wen-Jun and Xu, Xi-Tong and Shen, Jie and Wang, Zhe and Zhang, Shi-Le and Qu, Zhe},
  title = {{Spin-phonon coupling in van der Waals antiferromagnet VOCl}},
  journal = {Chinese Physics B},
  volume = {30},
  number = {10},
  pages = {107502},
  year = {2021},
  issn = {1674-1056},
  doi = {10.1088/1674-1056/ac041f},
  url = {https://cpb.iphy.ac.cn/article/doi/10.1088/1674-1056/ac041f},
}

@article{Mondal2025,
  author = {Priyanka Mondal and Daria I. Markina and Lennard Hopf and
             Lukas Krelle and Sai Shradha and Julian Klein and
             Mikhail M. Glazov and Iann Gerber and Kevin Hagmann and
             Regine von Klitzing and Kseniia Mosina and Zden{\v{e}}k Sofer and
             Bernhard Urbaszek},
  title = {{Raman polarization switching in {CrSBr}}},
  journal = {npj 2D Materials and Applications},
  volume = {9},
  pages = {22},
  year = {2025},
  doi = {10.1038/s41699-025-00542-8},
}

@article{Pimenta2021,
  author = {Marcos A. Pimenta and Geovani C. Resende and
             Henrique B. Ribeiro and Bruno R. Carvalho},
  title = {{Polarized Raman spectroscopy in low-symmetry 2D materials:
             angle-resolved experiments and complex number tensor elements}},
  journal = {Physical Chemistry Chemical Physics},
  volume = {23},
  pages = {27103--27123},
  year = {2021},
  doi = {10.1039/D1CP03626B},
}

@article{Resende2021,
  author = {Geovani C. Resende and Guilherme A. S. Ribeiro and
             Orlando J. Silveira and Jessica S. Lemos and Daniel Rhodes and
             Luis Balicas and Mauricio Terrones and Mario S. C. Mazzoni and
             Cristiano Fantini and Bruno R. Carvalho and Marcos A. Pimenta},
  title = {{Effects of dimensionality and excitation energy on the
             Raman tensors of triclinic {ReSe$_2$}}},
  journal = {Journal of Raman Spectroscopy},
  volume = {52},
  number = {12},
  pages = {2068--2080},
  year = {2021},
  doi = {10.1002/jrs.6212},
}

@article{Mao2019,
  author = {Nannan Mao and Xingzhi Wang and Yuxuan Lin and
             Bobby G. Sumpter and Qingqing Ji and Tom{\'a}s Palacios and
             Shengxi Huang and Vincent Meunier and Mildred S. Dresselhaus and
             William A. Tisdale and Liangbo Liang and Xi Ling and Jing Kong},
  title = {{Direct Observation of Symmetry-Dependent Electron--Phonon
             Coupling in Black Phosphorus}},
  journal = {Journal of the American Chemical Society},
  volume = {141},
  number = {48},
  pages = {18994--19001},
  year = {2019},
  doi = {10.1021/jacs.9b07974},
}

@article{Ling2016,
  author = {Xi Ling and Shengxi Huang and Eddwi H. Hasdeo and
             Liangbo Liang and William M. Parkin and Yuki Tatsumi and
             Ahmad R. T. Nugraha and Alexander A. Puretzky and
             Paul Masih Das and Bobby G. Sumpter and David B. Geohegan and
             Jing Kong and Riichiro Saito and Marija Drndic and
             Vincent Meunier and Mildred S. Dresselhaus},
  title = {{Anisotropic Electron--Photon and Electron--Phonon Interactions
             in Black Phosphorus}},
  journal = {Nano Letters},
  volume = {16},
  number = {4},
  pages = {2260--2267},
  year = {2016},
  doi = {10.1021/acs.nanolett.5b04540},
}

@article{Zawadzka2021,
  author = {Natalia Zawadzka and {\L}ucja Kipczak and Tomasz Wo{\'z}niak
             and Katarzyna Olkowska-Pucko and Magdalena Grzeszczyk
             and Adam Babi{\'n}ski and Maciej R. Molas},
  title = {{Anisotropic Optical and Vibrational Properties of {GeS}}},
  journal = {Nanomaterials},
  volume = {11},
  pages = {3109},
  year = {2021},
  doi = {10.3390/nano11113109},
}

@article{Antoniazzi2023,
  author = {Igor Antoniazzi and Natalia Zawadzka and Magdalena Grzeszczyk
             and Tomasz Wo{\'z}niak and Jordi Ib{\'a}{\~n}ez
             and Zahir Muhammad and Weisheng Zhao
             and Maciej R. Molas and Adam Babi{\'n}ski},
  title = {{The effect of temperature and excitation energy on Raman
             scattering in bulk {HfS$_2$}}},
  journal = {Journal of Physics: Condensed Matter},
  volume = {35},
  pages = {305401},
  year = {2023},
  doi = {10.1088/1361-648X/acce18},
}

@article{komarek2009strong,
  author = {Komarek, AC and Taetz, T and Fern{\'a}ndez-D{\'\i}az, MT and Trots, DM and M{\"o}ller, A and Braden, M},
  title = {{Strong magnetoelastic coupling in VOCl: Neutron and synchrotron powder x-ray diffraction study}},
  journal = {Physical Review B},
  volume = {79},
  number = {10},
  pages = {104425},
  year = {2009},
  doi = {10.1103/PhysRevB.79.104425},
}

@article{schonleber2009phase,
  author = {Sch{\"o}nleber, Andreas and Angelkort, Joachim and van Smaalen, Sander and Palatinus, Luk{\'a}{\v{s}} and Senyshyn, Anatoliy and Morgenroth, Wolfgang},
  title = {{Phase transition, crystal structure, and magnetic order in VOCl}},
  journal = {Physical Review B},
  volume = {80},
  number = {6},
  pages = {064426},
  year = {2009},
  doi = {10.1103/PhysRevB.80.064426},
}

@article{amirabbasi2023lattice,
  author = {Amirabbasi, Mohammad and Ekholm, Marcus},
  title = {{Lattice distortions and magnetic interactions in single-layer VOCl}},
  journal = {Physical Review Materials},
  volume = {7},
  number = {7},
  pages = {074003},
  year = {2023},
  doi = {10.1103/PhysRevMaterials.7.074003},
}

@article{wiedenmann1983magnetic,
  author = {Wiedenmann, A and Venien, JP and Palvadeau, P and Rossat-Mignod, J},
  title = {{Magnetic ordering of the quasi-two-dimensional system VOCl}},
  journal = {Journal of Physics C: Solid State Physics},
  volume = {16},
  number = {27},
  pages = {5339--5350},
  year = {1983},
  doi = {10.1088/0022-3719/16/27/016},
}

@article{carvalho2015symmetry,
  author = {Carvalho, Bruno R and Malard, Leandro M and Alves, Juliana M and Fantini, Cristiano and Pimenta, Marcos A},
  title = {{Symmetry-Dependent Exciton-Phonon Coupling in 2D and Bulk MoS$_2$ Observed by Resonance Raman Scattering}},
  journal = {Physical Review Letters},
  volume = {114},
  number = {13},
  pages = {136403},
  year = {2015},
  doi = {10.1103/PhysRevLett.114.136403},
}

@article{zhang2015phonon,
  author = {Zhang, Xin and Qiao, Xiao-Fen and Shi, Wei and Wu, Jiang-Bin and Jiang, De-Sheng and Tan, Ping-Heng},
  title = {{Phonon and Raman scattering of two-dimensional transition metal dichalcogenides from monolayer, multilayer to bulk material}},
  journal = {Chemical Society Reviews},
  volume = {44},
  number = {9},
  pages = {2757--2785},
  year = {2015},
  doi = {10.1039/c4cs00282b},
}

@article{molas2017raman,
  author = {Molas, Maciej R and Nogajewski, Karol and Potemski, Marek and Babi{\'n}ski, Adam},
  title = {{Raman scattering excitation spectroscopy of monolayer WS$_2$}},
  journal = {Scientific Reports},
  volume = {7},
  number = {1},
  pages = {5036},
  year = {2017},
  doi = {10.1038/s41598-017-05367-0},
}

@article{kipczak2026strong,
  author = {Kipczak, {\L}ucja and Wo{\'z}niak, Tomasz and Mohanty, Chinmay K and Antoniazzi, Igor and Walczyk, Kacper and Iwa{\'n}ski, Jakub and Oliwa, Przemys{\l}aw and Paw{\l}owski, Jan and Kalaiarasan, Meganathan and Sofer, Zden{\v{e}}k and others},
  title = {{Strong spin-lattice interaction in layered antiferromagnetic CrCl$_3$}},
  journal = {Communications Physics},
  year = {2026},
  doi = {10.1038/s42005-026-02870-7},
}

@article{kipczak2024resonant,
  author = {Kipczak, {\L}ucja and Karmakar, Arka and Grzeszczyk, Magdalena and Janiszewska, R{\'o}{\.z}a and Wo{\'z}niak, Tomasz and Chen, Zhaolong and Paw{\l}owski, Jan and Watanabe, Kenji and Taniguchi, Takashi and Babi{\'n}ski, Adam and others},
  title = {{Resonant Raman scattering of few layers CrBr$_3$}},
  journal = {Scientific Reports},
  volume = {14},
  number = {1},
  pages = {7484},
  year = {2024},
  doi = {10.1038/s41598-024-57622-w},
}

@article{loudon1964raman,
  author = {Loudon, Rodney},
  title = {{The Raman effect in crystals}},
  journal = {Advances in Physics},
  volume = {13},
  number = {52},
  pages = {423--482},
  year = {1964},
  doi = {10.1080/00018736400101051},
}

@incollection{cardona1982light,
  author = {Cardona, Manuel and G{\"u}ntherodt, Gernot},
  title = {Introduction},
  booktitle = {Light Scattering in Solids II: Basic Concepts and Instrumentation},
  editor = {Cardona, Manuel and G{\"u}ntherodt, Gernot},
  publisher = {Springer},
  series = {Topics in Applied Physics},
  volume = {50},
  pages = {1--18},
  year = {1982},
  doi = {10.1007/3-540-11380-0_13},
}

@article{pawbake2025magnetic,
  author = {Pawbake, Amit and Petot, Florian and Le Mardel{\'e}, Florian and Riccardi, Tristan and L{\'e}v{\^e}que, Julien and Piot, Benjamin A and Orlita, Milan and Coraux, Johann and Hubert, Michal and Dzian, Jan and others},
  title = {{Magnetic phases and zone-folded phonons in a frustrated van der Waals magnet}},
  journal = {ACS Nano},
  volume = {19},
  number = {26},
  pages = {23693--23702},
  year = {2025},
  doi = {10.1021/acsnano.5c03174},
}

@article{glawion2009electronic,
  author = {Glawion, S. and Scholz, M. R. and Zhang, Y.-Z. and Valent{\'i}, R. and Saha-Dasgupta, T. and Klemm, M. and Hemberger, J. and Horn, S. and Sing, M. and Claessen, Ralph},
  title = {{Electronic structure of the two-dimensional Heisenberg antiferromagnet VOCl: a multiorbital Mott insulator}},
  journal = {Physical Review B},
  volume = {80},
  number = {15},
  pages = {155119},
  year = {2009},
  doi = {10.1103/PhysRevB.80.155119},
}

@article{wang2021atomic,
  author = {Wang, W and Sun, R and He, S and Jia, Z and Su, C and Li, Y and Wang, Z},
  title = {{Atomic structure, work function and magnetism in layered single crystal VOCl}},
  journal = {2D Materials},
  volume = {8},
  number = {1},
  pages = {015027},
  year = {2021},
  doi = {10.1088/2053-1583/abc5cf},
}

@article{villalpando2022chemical,
  author = {Villalpando, Graciela and Ferrenti, Austin M and Singha, Ratnadwip and Song, Xiaoyu and Cheng, Guangming and Yao, Nan and Schoop, Leslie M},
  title = {{Chemical exfoliation toward magnetic 2D VOCl monolayers}},
  journal = {ACS Nano},
  volume = {16},
  number = {9},
  pages = {13814--13820},
  year = {2022},
  doi = {10.1021/acsnano.2c01858},
}

@article{velson2020rigorous,
  author = {Van Velson, Nathan and Zobeiri, Hamidreza and Wang, Xinwei},
  title = {{Rigorous prediction of Raman intensity from multi-layer films}},
  journal = {Optics Express},
  volume = {28},
  number = {23},
  pages = {35272--35283},
  year = {2020},
  doi = {10.1364/OE.403705},
}

@article{loudon1965theory,
  author = {Loudon, R},
  title = {{Theory of the resonance Raman effect in crystals}},
  journal = {Journal de Physique},
  volume = {26},
  number = {11},
  pages = {677--683},
  year = {1965},
  doi = {10.1051/jphys:019650026011067700},
}

@incollection{cardona2005resonance,
  author = {Cardona, Manuel},
  title = {Resonance phenomena},
  booktitle = {Light Scattering in Solids II:  \allowbreak Basic Concepts and Instrumentation},
  editor = {Cardona, Manuel and G{\"u}ntherodt, Gernot},
  publisher = {Springer},
  series = {Topics in Applied Physics},
  volume = {50},
  pages = {19--178},
  year = {1982},
  doi = {10.1007/3-540-11380-0_14},
}

@article{bogdanov2011abinitio,
  author = {Bogdanov, Nikolay A. and van den Brink, Jeroen and Hozoi, Liviu},
  title = {{Ab initio computation of $d$-$d$ excitation energies in low-dimensional Ti and V oxychlorides}},
  journal = {Physical Review B},
  volume = {84},
  number = {23},
  pages = {235146},
  year = {2011},
  doi = {10.1103/PhysRevB.84.235146},
}

@article{vamivakas2006exciton,
  author = {Vamivakas, A. N. and Walsh, A. and Yin, Y. and {\"U}nl{\"u}, M. S. and Goldberg, B. B. and Swan, A. K.},
  title = {{Exciton-mediated one-phonon resonant Raman scattering from one-dimensional systems}},
  journal = {Physical Review B},
  volume = {74},
  number = {20},
  pages = {205405},
  year = {2006},
  doi = {10.1103/PhysRevB.74.205405},
}

@article{Han2022BP,
  author = {Han, Shiyi and Zhao, Yan and Hung, Nguyen Tuan and Xu, Bo and Saito, Riichiro and Zhang, Jin and Tong, Lianming},
  title = {Complex Raman Tensor in Helicity-Changing Raman Spectra of Black Phosphorus under Circularly Polarized Light},
  journal = {The Journal of Physical Chemistry Letters},
  year = {2022},
  volume = {13},
  number = {5},
  pages = {1241--1248},
  doi = {10.1021/acs.jpclett.1c03826}
}

@article{Kim2015BP,
  author = {Kim, Jungcheol and Lee, Jae-Ung and Lee, Jinhwan and Park, Hyo Ju and Lee, Zonghoon and Lee, Changgu and Cheong, Hyeonsik},
  title = {Anomalous polarization dependence of {Raman} scattering and crystallographic orientation of black phosphorus},
  journal = {Nanoscale},
  year = {2015},
  volume = {7},
  pages = {18708--18715},
  doi = {10.1039/C5NR04349B}
}

@article{Mao2016BP,
  author = {Mao, Nannan and Wu, Juanxia and Han, Bowen and Lin, Jingjing and Tong, Lianming and Zhang, Jin},
  title = {Birefringence-Directed {Raman} Selection Rules in 2D Black Phosphorus Crystals},
  journal = {Small},
  year = {2016},
  volume = {12},
  number = {19},
  pages = {2627--2633},
  doi = {10.1002/smll.201600295}
}

@article{Sahu2025CrSBr,
  author = {Sahu, Satyam and Berrezueta-Palacios, Charlotte and Juergensen, Sabrina and Mosina, Kseniia and Sofer, Zden{\v{e}}k and Velick{\'y}, Mat{\v{e}}j and Kusch, Patryk and Frank, Otakar},
  title = {Resonance {Raman} scattering and anomalous anti-{Stokes} phenomena in {CrSBr}},
  journal = {Nanoscale},
  year = {2025},
  volume = {17},
  pages = {11539--11546},
  doi = {10.1039/D5NR00562K}
}

@article{antoniazzi2023effect,
  author = {Antoniazzi, Igor and Zawadzka, Natalia and Grzeszczyk, Magdalena and Wo{\'z}niak, Tomasz and Ib{\'a}{\~n}ez, Jordi and Muhammad, Zahir and Zhao, Weisheng and Molas, Maciej R. and Babi{\'n}ski, Adam},
  title = {{The effect of temperature and excitation energy on Raman scattering in bulk HfS$_2$}},
  journal = {Journal of Physics: Condensed Matter},
  volume = {35},
  number = {30},
  pages = {305401},
  year = {2023},
  issn = {1361-648X},
  doi = {10.1088/1361-648X/acce18},
  url = {https://iopscience.iop.org/article/10.1088/1361-648X/acce18}
}

@article{aftab2026layer,
  author = {Aftab, Muhammad and Mohanty, Chinmay Kumar and Ashfaq, Zain and Mehmood, Warisha and Wang, Xiaoli and Faugeras, Cl{\'e}ment and Ali, Wajid and Molas, Maciej R.},
  title = {{Layer-Dependent Phonons, Excitons, and Magneto-Optical Phenomena in CrSBr: A Mini Review}},
  journal = {arXiv preprint arXiv:2609.07425},
  year = {2026},
  doi = {10.48550/arXiv.2609.07425},
  url = {https://arxiv.org/abs/2609.07425},
}
